\documentclass[%
 amsmath,amssymb,
 aps,
 pre,
 twocolumn,
 floatfix
]{revtex4-2}
\usepackage{graphicx}
\usepackage{color}
\usepackage{amssymb}
\usepackage{amsmath}
\usepackage{epstopdf}
\usepackage[
    colorlinks=true,
    linkcolor=blue,
    citecolor=blue,
    urlcolor=blue,
    filecolor=blue
]{hyperref}

\begin{document}

\input{epsf}

\date{\today}

\title{Shortest-path percolation on spatially embedded networks}% Force line breaks with \\

\author{Chengda Han}
 \affiliation{School of Mathematics and Statistics, Research Center of Nonlinear Science, Wuhan Textile University, 430200, Wuhan, China}
\author{Dan Chen}%
 \email{danchen@wtu.edu.cn}
\affiliation{School of Mathematics and Statistics, Research Center of Nonlinear Science, Wuhan Textile University, 430200, Wuhan, China}%
\author{Changjiang Song}%
\affiliation{School of Mathematics and Statistics, Research Center of Nonlinear Science, Wuhan Textile University, 430200, Wuhan, China}%
\author{Qunjiao Zhang}%
\affiliation{School of Mathematics and Statistics, Research Center of Nonlinear Science, Wuhan Textile University, 430200, Wuhan, China}%
\author{Jie Liu}%
\affiliation{School of Mathematics and Statistics, Research Center of Nonlinear Science, Wuhan Textile University, 430200, Wuhan, China}%
\author{Gui-Jun Pan}%
 \email{pangj8866@hubu.edu.cn}
\affiliation{School of Physics, Hubei University, 430062, Wuhan, China}%

\begin{abstract} 
Long-range links markedly shorten transport paths in spatial networks, while their spatial distribution profoundly shapes the critical behavior of network fragmentation. To this end, we investigate shortest-path percolation on two-dimensional (2D) Kleinberg and Li spatially embedded networks with long-range links, performing finite-size scaling analyses benchmarked against Erd\"{o}s-R\'{e}nyi (ER) random networks and 2D regular lattices. Our results show that as the long-range link exponent $\alpha$ increases, the critical exponent ratios of Kleinberg networks gradually transition from values close to those of ER random networks to those of 2D regular lattices, with the crossover occurring near $\alpha = 2$. In contrast, under a fixed finite path budget, Li networks' critical exponent ratios deviate from those of ER random networks even at small $\alpha$, suggesting that the total-length constraint on long-range links during network construction may shape critical percolation behavior. We also normalize the absolute path budget $C$ by the network's initial average shortest-path length $\ell_0$ to define the relative path budget $c = C/\ell_0$, probing the crossover between finite- and infinite-budget percolation behaviors. Simulation results on Kleinberg networks suggest that this crossover may occur near $C = \ell_0$ for small $\alpha$ and shift into the regime $C < \ell_0$ as $\alpha$ increases.
\end{abstract}

\maketitle
\makeatletter
\newcommand{\Rmnum}[1]{\expandafter\@slowromancap\romannumeral #1@}
\makeatother

\section{Introduction}
\label{1}
Percolation theory examines how changes in local connections cause a system to gain or lose macroscopic connectivity~\cite{fan2020universal}. The emergence or disappearance of a giant connected component typically marks a percolation transition. The threshold measures a network's ability to retain large-scale connectivity under random failures or targeted attacks~\cite{callaway2000network}, while critical scaling describes how connected clusters are organized near the transition~\cite{cirigliano2024scaling}. For example, preferentially removing high-degree nodes fragments a scale-free network more readily than removing the same fraction of nodes at random~\cite{albert2000error}. In interdependent networks, a local failure can propagate from one network to another through dependencies between nodes, triggering a cascade of failures among initially undamaged nodes~\cite{buldyrev2010cascade}. Even under the same removal rule, differences in the initial network structure can change how connected clusters scale near criticality~\cite{li2011percolation}. In real transportation networks, analyzing connectivity based on traffic conditions on individual road segments can identify bottlenecks critical to maintaining traffic flow~\cite{li2015traffic}. Classical random graph theory relates percolation properties to the degree distribution and provides a benchmark for assessing the structural robustness of communication, transportation, and power networks~\cite{callaway2000network,li2021percolation,artime2024robustness}.

Recent studies have further shown that network structure and percolation rules jointly shape critical behavior. For example, in the limited path percolation model~\cite{lopez2007limited}, requiring shortest paths after edge removal to remain within a prescribed multiple of their original lengths can cause large-scale effective communication to break down in Erd\"{o}s--R\'{e}nyi (ER)~\cite{erdos1959random} random networks that still contain a giant connected component. In locally tree-like random networks, strong degree heterogeneity can give rise to nontrivial crossover scaling and a breakdown of hyperscaling relations~\cite{cirigliano2024scaling}. In explosive percolation with competitive link addition, sampling each realization near its own pseudocritical point recovers standard finite-size scaling~\cite{li2023explosive}. Building on gap-scaling analyses of jumps in the size of the largest cluster, recent work uses temporal self-similarity to distinguish several universality classes of network percolation~\cite{fan2020universal,fang2026temporal}. When a third node regulates whether a link is active, the resulting triadic interactions can drive periodic or chaotic dynamics of the percolation order parameter~\cite{sun2023dynamic}.

The shortest-path percolation (SPP) model was recently introduced to describe how successive demands gradually exhaust resources in transport networks and was studied on ER random networks~\cite{kim2024shortestpath}. For a fixed finite path budget $C$, they find that SPP on ER networks has the same critical behavior as ordinary bond percolation, and the giant connected component shrinks gradually as links are removed; for infinite budget, the changes in the giant connected component near the critical point are more abrupt compared to ordinary bond percolation. A subsequent study of random scale-free networks~\cite{kim2026scalefree} found that the critical behavior at $C=1$ depends on the degree distribution exponent. For the cases they examine with $C>1$, the critical scaling of the percolation strength and the average cluster size depends only weakly on this exponent. Their estimates of these two exponent ratios for finite and infinite budgets are close to the corresponding ER estimates. Recent work also models path-by-path resource consumption in quantum communication networks~\cite{meng2025path}. In a fiber-optic quantum network model, simulations yield a finite path budget for which the degradation curves closely match those obtained with unrestricted paths~\cite{francheto2026shortestpath}.

In spatially embedded systems such as transportation and power networks~\cite{chen2026community}, nodes occupy fixed geographic locations. Long-range links can reduce the number of hops required for transport, but they typically cost more to build~\cite{barthelemy2011spatial,li2011dimension}. This trade-off motivates examining how the spatial distribution of long-range links and the path budget jointly affect critical behavior and the dynamics of path consumption. The distribution of link lengths can alter the critical behavior of ordinary percolation~\cite{li2011percolation}, and the fractal geometry of the node set and its long-range connections can together determine whether a giant component forms~\cite{amit2023fractal}. In spatial $k$-core percolation, the characteristic link length can change both the type of transition and the mechanism by which failures spread~\cite{xue2024nucleation}. The Kleinberg~\cite{kleinberg2000navigation,kleinberg2000smallworld} and Li~\cite{li2010towards,li2013optimal} network models were introduced to describe transport in real-world spatial networks. Subsequent studies have used these models extensively to investigate how the spatial distribution of long-range links affects navigation efficiency and transport performance~\cite{roberson2006kleinberg,kosmidis2008structural,cartozo2009extended,hu2011possible,oliveira2014enhanced,wang2014empirical,huang2014navigation,niu2016biased,pan2016biased,dasilva2018decentralized,chen2019correlations,wu2026resistance}. Both models add long-range links to a $d$-dimensional regular lattice. The probability of adding a long-range link between nodes $i$ and $j$ is proportional to $r^{-\alpha}$, where $r$ is their spatial separation. The exponent $\alpha$ thus controls the distribution of long-range links across spatial scales. In the Kleinberg model at $\alpha=d$, the expected number of steps for greedy routing with local information grows polylogarithmically with the linear size of the lattice~\cite{kleinberg2000navigation,kleinberg2000smallworld}.
In particular, when the total length of long-range links is constrained, path searches based on either local or global information have been shown to yield optimal transport near $\alpha=d+1$~\cite{li2010towards,li2013optimal}. Subsequent work showed that the extent to which long-range links enhance electrical transport depends on how the conductance of individual links decays with their length~\cite{oliveira2014enhanced}. Studies of biased random walks compared how local information affects search efficiency in the two models~\cite{niu2016biased,pan2016biased}, while studies of decentralized routing with multiple packets revealed how the distribution of long-range links affects congestion~\cite{dasilva2018decentralized}. In both classes of spatially embedded networks, the communicability sequence entropy was also found to be significantly correlated with the effective conductance~\cite{chen2019correlations}. When transport performance is quantified by the average resistance distance, optimal transport occurs at $\alpha \approx d+1$ in Li networks with a total cost constraint and at $\alpha \approx 0$ in Kleinberg networks without such a constraint~\cite{wu2026resistance}.

When serving a transport request consumes the links along its path, each completed request changes the routes available to subsequent requests, thereby coupling transport dynamics to the evolution of network connectivity. This naturally raises the question of how the spatial distribution of long-range links shapes the loss of macroscopic connectivity as links are progressively removed along shortest paths.
To address this question, we study SPP on 2D Kleinberg and Li networks, using ER random networks and 2D regular lattices as benchmarks to examine how the spatial distribution of long-range links and a constraint on their total cost affect critical behavior. Our numerical results show that the SPP critical exponents for the spatially embedded networks depend on $\alpha$. As $\alpha$ increases, the critical exponent ratios for Kleinberg networks shift from values close to those for ER random networks to values close to those for 2D regular lattices, with a crossover near $\alpha=2$. Under a finite path budget, the critical exponent ratios for Li networks also depend on the constraint on the total length of the added long-range links. To probe the crossover between finite- and infinite-budget regimes of SPP, we define the relative path budget $c=C/\ell_0$, where $\ell_0$ is the average shortest-path length of the initial network, and use it to test whether the crossover occurs when $C$ is comparable to $\ell_0$. For the system sizes we examine, simulations of Kleinberg networks suggest that the crossover lies near $c=1$ for small $\alpha$ and can occur in the range $c<1$ for larger $\alpha$.

The remainder of this paper is organized as follows. Section~\ref{2} describes the construction of the Kleinberg and Li networks and reviews the SPP model. Section~\ref{3} examines the percolation behavior of each spatially embedded network model for different values of the long-range link exponent $\alpha$ and the absolute path budget $C$, and presents the results of the finite-size scaling (FSS) analysis. Section~\ref{4} investigates the crossover between finite- and infinite-budget percolation behavior as the relative path budget is varied. Section~\ref{5} summarizes the main conclusions.

\section{Models and methods}
\label{2}
\subsection{Spatially embedded network models}
In nonspatial network models, such as ER~\cite{erdos1959random} random networks and Barab\'{a}si--Albert~\cite{barabasi1999emergence} scale-free networks, the network structure is characterized primarily by the nodes and their connections. The distance between two nodes is typically measured by the number of links along a shortest path between them. These models require no physical coordinates for the nodes, and their link formation rules are independent of spatial separation. In real systems embedded in physical space, such as transportation networks and power grids, node locations and physical link lengths shape network connectivity and directly affect construction and maintenance costs. These considerations motivate the explicit incorporation of spatial metrics into the conventional topological description~\cite{barthelemy2011spatial}. Spatially embedded network models assign coordinates to nodes and incorporate their spatial arrangement into the rules for link formation, providing a framework for capturing the spatial constraints and topological properties of real systems.

\begin{figure}[!h]
\centering
\includegraphics[width=0.95\linewidth]{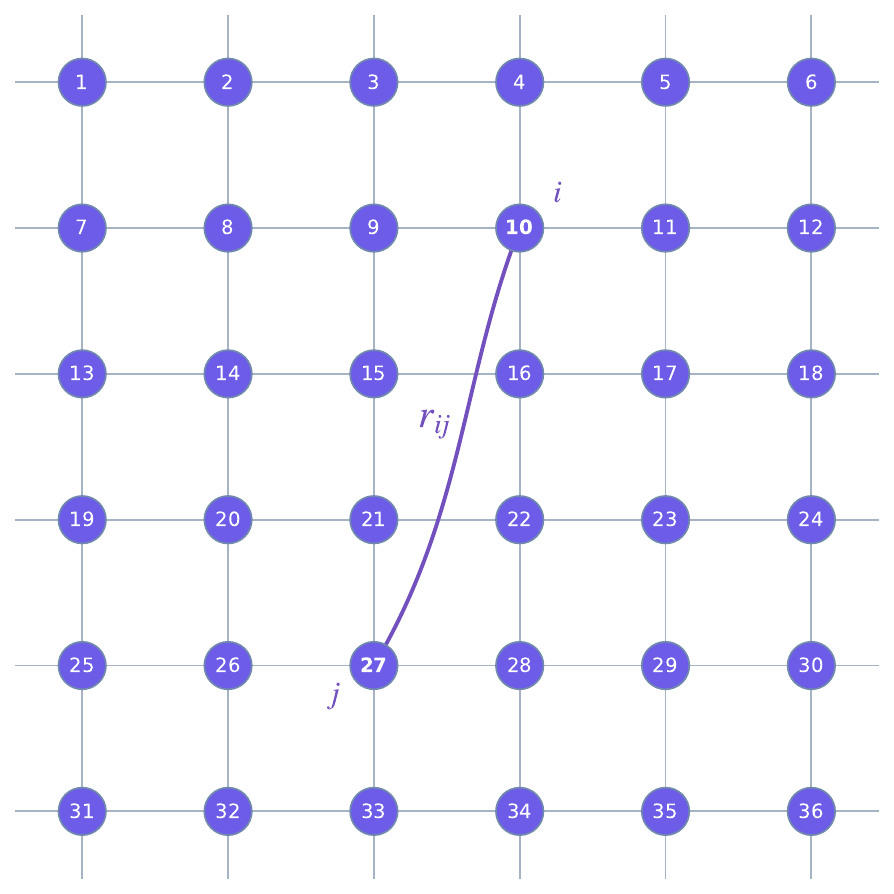}
\caption{An illustration of adding a long-range link to a 2D regular lattice with $N=6\times6$ nodes.}\label{Fig1}
\end{figure}

We study two spatially embedded network models with long-range links, the Kleinberg and Li models. Both start from a 2D square lattice with periodic boundary conditions and add long-range links according to the spatial separation between nodes (see Fig.~\ref{Fig1} for an illustration). The Kleinberg model fixes the number of long-range links, and the Li model imposes a constraint on their total long-range length.
For a direct comparison, both models use the same lattice substrate, with spatial dimension $d=2$ and $N=L^2$ nodes, where $L$ is the linear size of the lattice. Under periodic boundary conditions, each node is connected to its four nearest neighbors, yielding $2N$ short-range links. The spatial distance between nodes $i$ and $j$ is given by the periodic Manhattan distance,
\begin{equation}
 r_{ij}=\sum_{\mu=1}^{2}\min\bigl(|x_{i\mu}-x_{j\mu}|,L-|x_{i\mu}-x_{j\mu}|\bigr),
 \label{eq:methods_distance}
\end{equation}
where $x_{i\mu}\in\{0,\ldots,L-1\}$ is the coordinate of node $i$ along dimension $\mu$. We exclude self-loops and duplicate links and add long-range links only between node pairs with $r_{ij}\geq 2$. Spatial distance determines the formation and physical cost of long-range links. We measure shortest-path lengths in terms of topological distance by assigning unit length to every link.

\subsubsection{Kleinberg model}
The Kleinberg model adds long-range links to a regular lattice with a connection probability that decays as a power of distance~\cite{kleinberg2000navigation,kleinberg2000smallworld}. We use an undirected variant of the original directed model. We visit the nodes in index order and use each node $i$ as the source of $q$ long-range links. Let $\mathcal A_i$ be the current set of nodes that have no link to $i$ and satisfy $r_{ij}\geq 2$. The conditional probability of selecting target $j$ is
\begin{equation}
 \pi_i(j\mid\mathcal A_i)=\frac{r_{ij}^{-\alpha}}{\displaystyle\sum_{k\in\mathcal A_i}r_{ik}^{-\alpha}},\qquad j\in\mathcal A_i,
 \label{eq:methods_kernel}
\end{equation}
where $\alpha\geq 0$ controls the spatial distribution of long-range links. We update the candidate set after each addition to exclude self-loops and multiple links. Equivalently, we can sample targets with distance-dependent weights and draw again if the proposed link already exists. At $\alpha=0$, all eligible targets are equally likely. As $\alpha$ increases, nearby targets become more likely. Equation~\eqref{eq:methods_kernel} gives the probability of choosing a particular target conditional on the candidate set. The resulting distribution of link lengths also depends on the number of eligible targets in each distance shell~\cite{li2013optimal}.

After the network is constructed, the total number of new long-range links is $qN$. Considering that the 2D periodic regular lattice contains $2N$ short-range links, the initial total number of edges of the resulting network is $M_0 = (2 + q)N$, and the corresponding average degree is
\begin{equation}
 \langle k\rangle_0=\frac{2M_0}{N}=4+2q.
 \label{eq:methods_kleinberg_degree}
\end{equation}
For fixed $q$, the initial average degree is independent of the distance exponent $\alpha$ and the system size $N$. In this paper, we set $q=1$, so each node adds one long-range link as a source, yielding $M_0=3N$ and $\langle k\rangle_0=6$. Thus, for a given network size, varying $\alpha$ changes the spatial distribution of long-range links while keeping the initial link count and average degree fixed. This allows us to examine how the spatial arrangement of long-range links affects network structure and dynamics at fixed link density.

\subsubsection{Li model}
The Li model constrains the total length of the long-range links added to the lattice~\cite{li2010towards,li2013optimal}. In the original construction, each step starts at a randomly chosen node and adds one long-range link. The process continues until the total cost approaches the prescribed budget. Let $\mathcal E_{\mathrm{lr}}$ denote the set of added long-range links. Their total spatial cost is
\begin{equation}
 W=\sum_{\{i,j\}\in\mathcal E_{\mathrm{lr}}}r_{ij}\leq B,\qquad B=bN,
 \label{eq:methods_cost}
\end{equation}
where $B$ is the total length budget and $b$ is the budget per node. Following Refs.~\cite{li2010towards,li2013optimal}, we use $b=1$ (i.e., $B=N$) unless otherwise specified. This budget applies only to the construction of long-range links. Lattice links do not count toward this construction budget, which is independent of the SPP path budget $C$.

In our undirected construction, every addition must fit within the remaining budget. With accumulated cost $W$ and remaining budget $R=B-W$, let $\mathcal U_R$ contain all unordered pairs of nonadjacent nodes satisfying $2\leq r_{ij}\leq R$. We draw a long-range link from this set with probability
\begin{equation}
 \Pr\bigl(\{i,j\}\mid\mathcal U_R\bigr)
 =\frac{r_{ij}^{-\alpha}}{\displaystyle\sum_{\{u,v\}\in\mathcal U_R}r_{uv}^{-\alpha}},
 \label{eq:methods_li_sampling}
\end{equation}
where $\{i,j\}\in\mathcal U_R$ and $\alpha\geq0$ is the distance exponent. After each addition, we update the accumulated cost and the set of eligible pairs. Sampling stops when the remaining budget cannot cover any eligible link. The realized cost thus satisfies $W \leq B$ and can fall short of the budget. The distribution of link lengths depends on $\alpha$, the number of eligible pairs at each distance, and the remaining budget.

In the Kleinberg model, each node adds a fixed number of long-range links as a source. In  Li networks, sampling from the global set of eligible pairs makes the number of long-range links depend on the length budget and the particular sequence of draws. If $M_{\mathrm{lr}}=|\mathcal E_{\mathrm{lr}}|$ long-range links are added, the initial link count is $M_0=2N+M_{\mathrm{lr}}$ and the initial average degree is
\begin{equation}
 \langle k\rangle_0=\frac{2M_0}{N}
 =4+\frac{2M_{\mathrm{lr}}}{N}.
\end{equation}
For given $N$ and $b$, the budget upper limit $B=bN$ is independent of $\alpha$, but the actual number of long-range links and the initial average degree may change with $\alpha$. The Kleinberg model fixes the number of long-range links, and the Li model imposes a fixed budget on their total length. The two models thus provide complementary frameworks for studying how different spatial wiring rules affect network structure and dynamics. We emphasize that these constraints apply only during the initial construction of the network. The subsequent SPP process is carried out on the resulting spatial network.

\subsection{Shortest-path percolation}
After constructing the spatially embedded network, we study SPP~\cite{kim2024shortestpath} on the resulting initial network $G_0=(V,E_0)$. Let $G_t=(V,E_t)$ denote the network topology immediately before demand $t$ is processed, where $t > 0$. At each iteration, an ordered origin-destination pair $(o_t,d_t)$ is sampled uniformly at random from all ordered pairs of distinct nodes. Let $Q_t$ denote the shortest-path length between these nodes in the current unweighted network. Given a maximum allowed path length $C$, the corresponding demand is satisfied only if $d_t$ is reachable from $o_t$ and $Q_t\leq C$. If one shortest path satisfying this condition can be found (if there are multiple such paths, one is selected at random), all edges along that path are removed from $G_t$. Otherwise, the network remains unchanged. This procedure is then repeated on the updated network. All nodes are retained throughout the percolation process, while both short-range and long-range edges may be removed.

The parameter $C$ sets the maximum path length allowed for each demand, thereby governing the spatial extent of edge removals and their correlations. When $C=1$, an edge is removed only if the two randomly selected nodes are directly connected. Thus, when only successful removal events are considered, the process is equivalent to uniform random edge removal, i.e., ordinary bond percolation. A finite budget corresponds to $C$ remaining finite as $N\to\infty$, whereas an infinite budget corresponds to $C$ diverging in this limit~\cite{kim2024shortestpath}. Here, we use $C=N$ to investigate the infinite-budget regime. In a finite network, the shortest-path length between any two reachable nodes is at most $N-1$, so this choice makes the path-length constraint inactive. In contrast to independent random edge removal at $C=1$, edge removal for $C>1$ depends on the shortest-path structure of the current network, and a single successful demand may remove multiple edges simultaneously. Consequently, the percolation process exhibits pronounced path dependence and correlations among edge removals.

To quantify the percolation behavior of the network, let $M_0=|E_0|$ denote the initial number of edges. The fraction of edges removed before demand $t$ is
\begin{equation}
 p_t=1-\frac{|E_t|}{M_0}.
\end{equation}
Let $s_1\geq s_2\geq\cdots$ denote the sizes of the connected components in the current network, ranked in descending order. The percolation strength $P$ is defined as the fraction of nodes belonging to the largest connected component,
\begin{equation}
 P=\frac{s_1}{N}.
\end{equation}
At the same time, the average cluster size $S$ is adopted to represent the scale characteristics of the remaining connected components except for the largest connected component, which is defined as
\begin{equation}
 S=\frac{\displaystyle\sum_{a\geq2}s_a^2}
 {\displaystyle\sum_{a\geq2}s_a}.
\end{equation}
We set $S=0$ when the denominator vanishes. We track $P$ and $S$ as functions of the fraction $p$ of removed links to characterize the loss of connectivity and its critical behavior under different path budgets. All results reported below are averaged over multiple independent realizations. Table~\ref{table:1} lists the number of independent realizations used for each combination of path budget $C$ and network size $N$.

\begin{table}[!h]
\centering
\caption{Number of independent realizations of SPP on spatially embedded networks. For different path budgets $C$ and network sizes $N$, we report the number of independent realizations used for statistical averaging.}\label{table:1}
\begin{ruledtabular}
\begin{tabular}{ccccc}
$N$ & $C=1$ & $C=2$ & $C=3$ & $C=N$ \\
\hline
$2^{10} \leq N < 2^{18}$ & 5000 & 5000 & 5000 & 5000\\
$2^{18} \leq N < 2^{20}$ & 4000 & 4000 & 4000 & 4000\\
$N = 2^{20}$ & 2000 & 2000 & 2000 & 2000\\
\end{tabular}
\end{ruledtabular}
\end{table}

\section{Results}
\label{3}
For $d$-dimensional Kleinberg networks in which the long-range connection probability between nodes separated by a distance $r$ scales as $P(r)\sim r^{-\alpha}$, decentralized navigation based on local information is optimal at $\alpha_{\mathrm{opt}}=d$~\cite{kleinberg2000navigation,kleinberg2000smallworld}, corresponding to $\alpha_{\mathrm{opt}}=2$ in two dimensions. Here, we investigate whether this optimal navigation exponent also corresponds to distinctive critical behavior or path-consumption dynamics in SPP. Using the 2D regular lattice as a reference, we compare the critical exponents and characteristic demand scales of Kleinberg and Li networks for different values of the topological parameter $\alpha$ and path budget $C$. SPP removes globally shortest paths, whereas decentralized navigation relies solely on local information. Determining whether navigation optimality carries over to SPP therefore requires separate analyses of the dependence of critical observables and the number of demands on network size. In this section, we consider $\alpha=0,1,\ldots,5$ for both spatial network models and focus primarily on $C=1,2,3,N$.

\subsection{Kleinberg networks}
\begin{figure*}[!tbp]
%\centering
\includegraphics[width=0.85\linewidth]{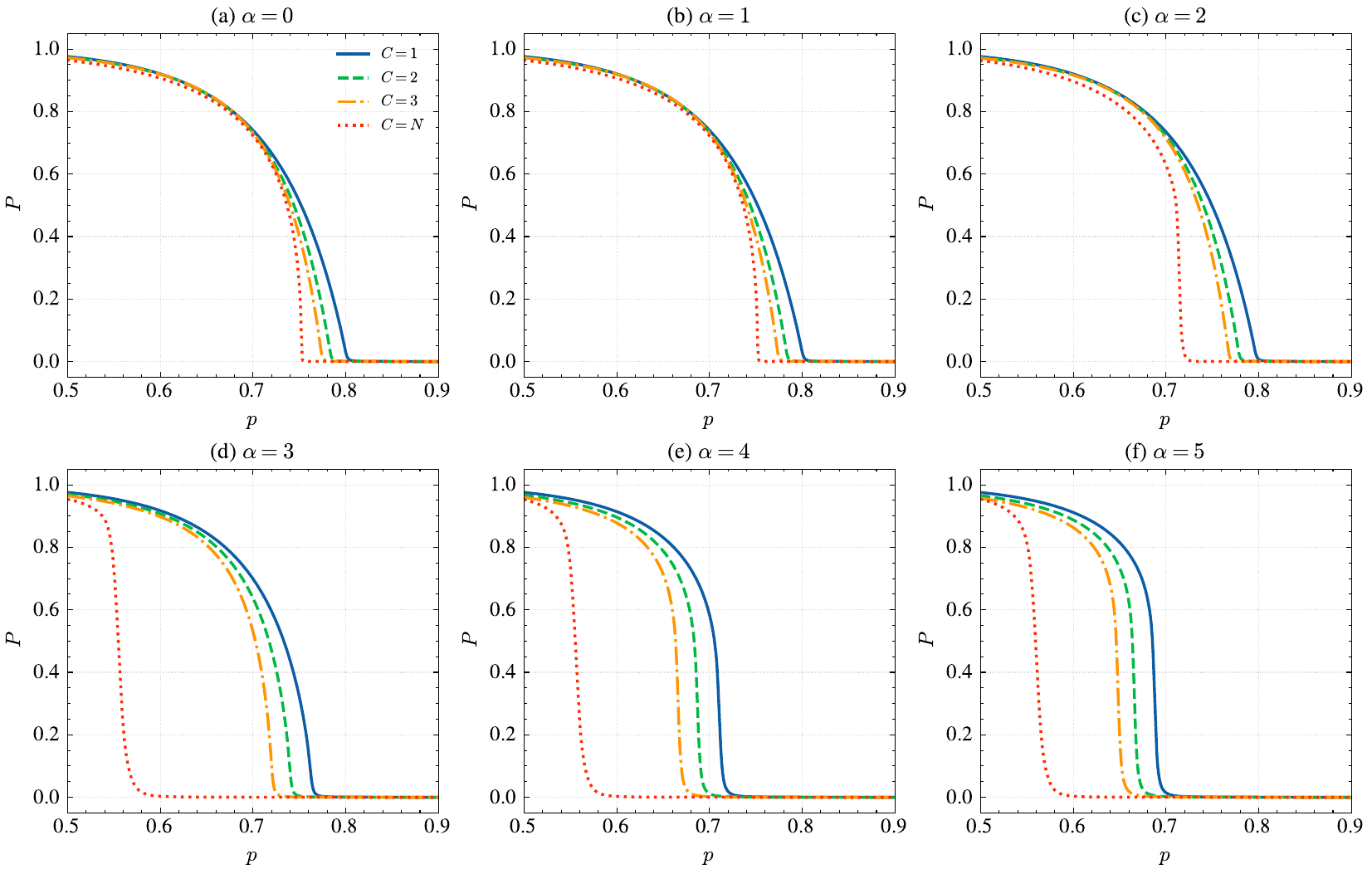}
\caption{Percolation strength $P$ as a function of the fraction of removed edges $p$ for Kleinberg networks with different path budgets ($C=1,2,3,N$) and a fixed network size of $N=2^{20}$. The distance decay exponent $\alpha$, which governs the spatial distribution of long-range links in Kleinberg networks, is set to (a) $\alpha=0$, (b) $\alpha=1$, (c) $\alpha=2$, (d) $\alpha=3$, (e) $\alpha=4$, and (f) $\alpha=5$, respectively.}\label{Fig2}
\end{figure*}

Figure~\ref{Fig2} shows the percolation strength $P$ as a function of the fraction of removed edges $p$ for Kleinberg networks with different values of $\alpha$ and $C$. For finite $C$, the curves at fixed $C$ have very similar shapes for $\alpha=0,1,2$. As $C$ increases, the curves progressively shift to the left, indicating a decrease in the percolation threshold $p_c$, as shown in Figs.~\ref{Fig2}(a)-(c). As $\alpha$ increases, the curves at fixed $C$ shift to the left, corresponding to a further decrease in $p_c$. In particular, a pronounced leftward shift is observed for finite $C$ as $\alpha$ increases from $2$ to $3$ [Figs.~\ref{Fig2}(c) and (d)]. When $\alpha$ increases further to $4$ and $5$, the curves at fixed $C$ continue to shift leftward, while their overall behavior remains qualitatively similar [Figs.~\ref{Fig2}(e) and (f)]. The rapid decline in $P$ at smaller $p$ indicates that a smaller fraction of edges needs to be removed to reach a comparable percolation strength. The narrowing of the decline interval further indicates that the rapid change in $P$ is concentrated within a smaller range of $p$.

In the infinite-budget regime (i.e., $C=N$), the percolation strength curves shift markedly to the left and exhibit a steeper decline than those for finite budgets. Their evolution also varies with the spatial parameter $\alpha$. Specifically, for $\alpha=0$ and $1$, the curves at $C=N$ have very similar shapes and percolation thresholds $p_c$. At $\alpha=2$, the decline becomes steeper, and the corresponding threshold $p_c$ decreases further, as illustrated by the red dashed curves in Figs.~\ref{Fig2}(a)-(c). As $\alpha$ increases further to $3$, the curve shifts markedly to the left, with $P$ decreasing rapidly over a narrow interval of $p$. For $\alpha=3,4,5$, the infinite-budget curves exhibit similar trends and remain well separated from the finite-budget curves along the $p$ axis, as shown in Figs.~\ref{Fig2}(d)-(f).

\begin{figure*}[!tbp]
\centering
\includegraphics[width=0.85\linewidth]{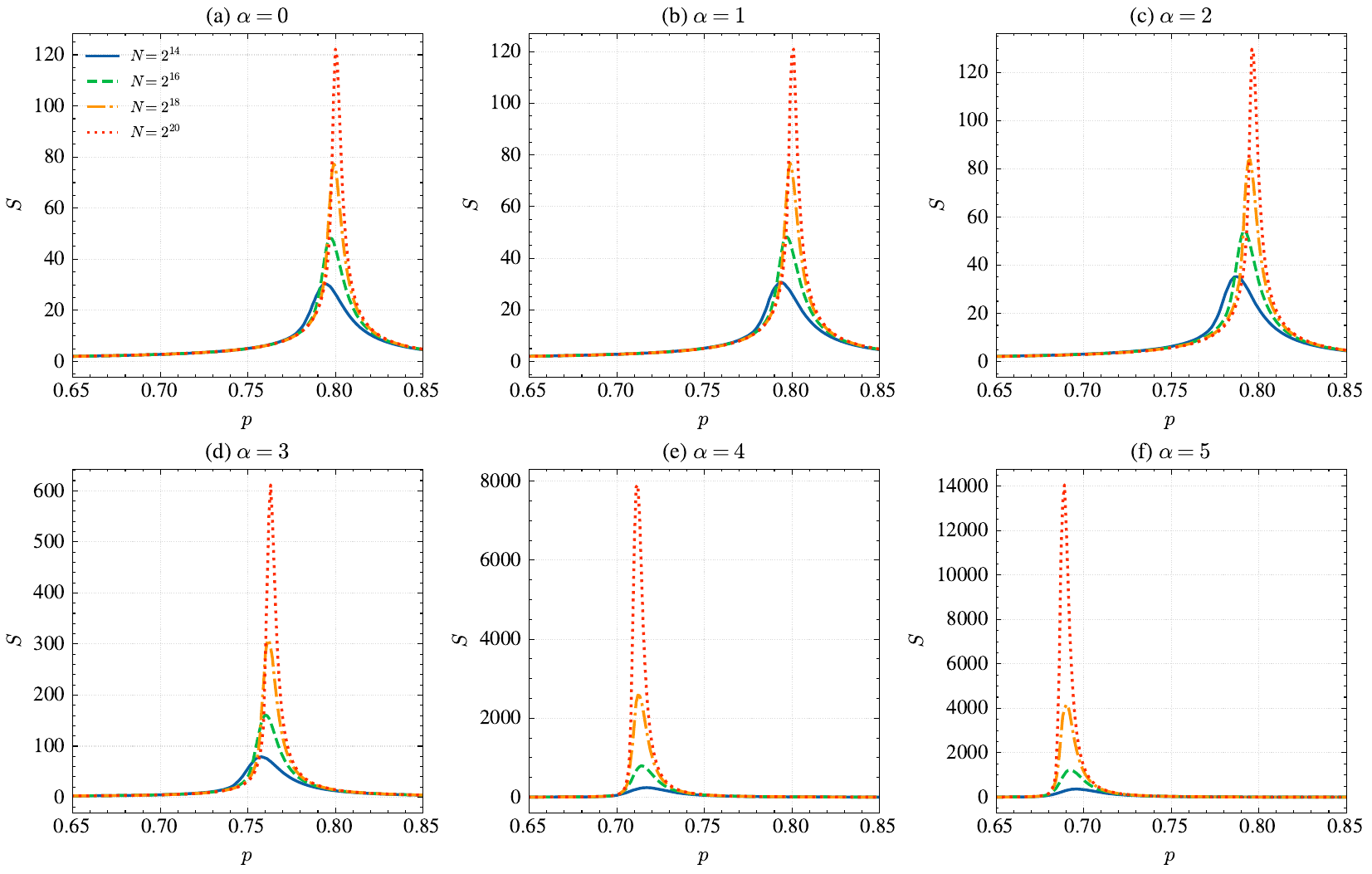}
\caption{Average cluster size $S$ as a function of the fraction of removed edges $p$ for Kleinberg networks with different network sizes $N$. Here, $C=1$, and the distance decay exponent $\alpha$, which governs the spatial distribution of long-range links in Kleinberg networks, is set to (a) $\alpha=0$, (b) $\alpha=1$, (c) $\alpha=2$, (d) $\alpha=3$, (e) $\alpha=4$, and (f) $\alpha=5$, respectively.}\label{Fig3}
\end{figure*}

The percolation strength $P$ measures only the fraction of nodes in the largest connected component and therefore does not distinguish whether the remaining nodes form a few large clusters or many small ones. To provide this complementary information, we consider the average cluster size and examine its dependence on the system size $N$. For simplicity, we first fix $C=1$ and investigate the average cluster size $S$ as a function of the fraction of removed edges $p$ for different $N$, as shown in Fig.~\ref{Fig3}. As edges are removed, large clusters form outside the largest connected component and subsequently fragment, causing $S$ to first increase and then decrease. The fraction of removed edges at which $S$ reaches its maximum $S_c(N)$ defines the pseudocritical threshold $p_c(N)$~\cite{kim2024shortestpath}. All panels in Fig.~\ref{Fig3} use the same horizontal-axis range to facilitate comparisons between the $S$ curves for different $\alpha$. For $\alpha=0,1,2$, both the peak height $S_c(N)$ and its location $p_c(N)$ are very similar at a given $N$, consistent with the percolation results for finite $C$ in Fig.~\ref{Fig2}. As $N$ increases from $2^{12}$ to $2^{20}$, the peak height increases and the pseudocritical threshold shifts toward larger fractions of removed edges [Figs.~\ref{Fig3}(a)-(c)], in agreement with the results for ER random networks~\cite{kim2024shortestpath}. For larger $\alpha$, the peak height exhibits a stronger dependence on system size. In particular, for $\alpha \geq 3$, $S_c(N)$ exceeds the corresponding values for $\alpha \leq 2$ by more than an order of magnitude, as shown in Figs.~\ref{Fig3}(d)-(f). Meanwhile, at a fixed system size $N$, $p_c(N)$ decreases as $\alpha$ increases, consistent with the behavior of $P$ under finite path budgets in Figs.~\ref{Fig2}(d)-(f). Thus, in the conventional ensemble, the average cluster size reaches its maximum after a smaller fraction of edges has been removed.

For an infinite path budget, $S$ exhibits behavior distinct from that observed under finite budgets. As $N$ increases, the pseudocritical threshold shifts toward a smaller fraction of removed edges, consistent with the results for ER random networks~\cite{kim2024shortestpath} [see Figs.~S1(a)-(c) in the Supplemental Material]. For $\alpha=0,1$, the peak heights $S_c(N)$ are similar at a given system size. At $\alpha=2$, however, $S_c(N)$ is more than an order of magnitude larger, and $p_c(N)$ is markedly lower than the corresponding values for $\alpha=0,1$. This distinction is absent under finite budgets [Fig.~\ref{Fig3}(c)]. Moreover, for $\alpha=2$, $p_c(N)$ instead shifts toward a larger fraction of removed edges as $N$ increases. For $\alpha=3,4,5$, the pseudocritical thresholds $p_c(N)$ are close to one another, while the peak heights $S_c(N)$ for the larger system sizes are of the same order of magnitude [Figs.~S1(d)-(f)]. A panel-by-panel comparison of Fig.~\ref{Fig3} and Fig.~S1 reveals particularly pronounced differences in both $S_c(N)$ and $p_c(N)$ between the two budget regimes at $\alpha=2$: the infinite budget yields a larger peak height and a lower pseudocritical threshold.

\begin{figure}[!tbp]
\centering
\includegraphics[width=1.0\linewidth]{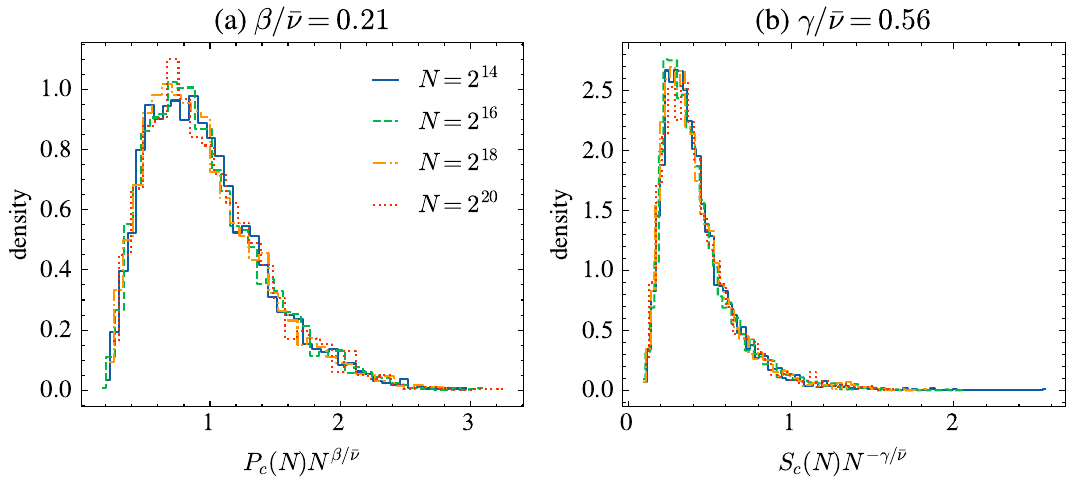}
\caption{FSS analysis of SPP on Kleinberg networks of different sizes \(N\) using the event-based ensemble. (a) \(P_c(N)N^{\beta/\bar{\nu}}\) with \(\beta/\bar{\nu} \approx 0.21\). (b) \(S_c(N)N^{-\gamma/\bar{\nu}}\) with \(\gamma/\bar{\nu} \approx 0.56\). In both panels, the distance-decay exponent is \(\alpha=0\) and the path budget is \(C=N\).}\label{Fig4}
\end{figure}

In the event-based ensemble, we measure the percolation strength $P_c(N)$ and average cluster size $S_c(N)$ at each realization's single-instance pseudocritical point. The event can occur at a different removed fraction $p$ in each realization. Each realization thus contributes one configuration. In that configuration, $P_c(N)$ is the fraction of nodes in the largest component, and $S_c(N)$ is the node-weighted mean size of the remaining clusters. For $C = N$ and $\alpha=0$, Fig.~\ref{Fig4} shows probability densities for the rescaled observables at different system sizes in panels (a) and (b), respectively. We analyze both distributions by FSS. The probability densities of $P_c(N)N^{\beta/\bar\nu}$ and $S_c(N)N^{-\gamma/\bar\nu}$ collapse with $\beta/\bar\nu \approx 0.21$ and $\gamma/\bar\nu \approx 0.56$. These exponent ratios are close to the infinite-budget ER estimates $(0.21\pm0.01,0.55\pm0.01)$~\cite{kim2024shortestpath}.

\begin{figure*}[!tbp]
\centering
\includegraphics[width=0.85\linewidth]{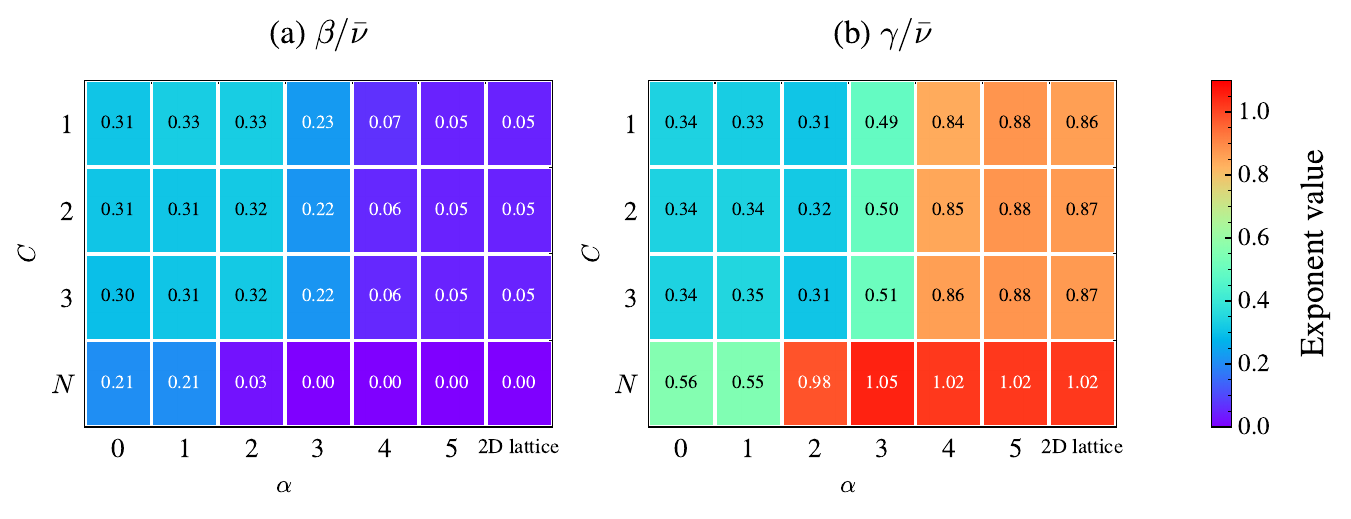}
\caption{Critical exponent ratios for Kleinberg networks at different values of \(\alpha\) and \(C\). Panels (a) and (b) show $\beta/\bar\nu$ and $\gamma/\bar\nu$, respectively. The last column shows the results for the 2D regular lattice at the same path budgets, as reported in Table~S1. All values are rounded to two decimal places, and standard deviations are omitted.}
\label{Fig5}
\end{figure*}

Repeating the analysis of Fig.~\ref{Fig4} at other values of $\alpha$ and $C$ gives the exponent ratios in Fig.~\ref{Fig5}. For finite budgets $C=1,2,3$ and $\alpha=0,1,2$, each exponent ratio varies little across these parameter values. Both are close to the finite-budget ER result, $\beta/\bar\nu \approx \gamma/\bar\nu \approx 1/3$~\cite{kim2024shortestpath}. Between $\alpha=2$ and $\alpha=3$, the finite-budget estimates of $\beta/\bar\nu$ and $\gamma/\bar\nu$ change appreciably; for $C=1$, they shift from $(\beta/\bar\nu, \gamma/\bar\nu) = (0.33\pm0.01,0.31\pm0.01)$ to $(\beta/\bar\nu, \gamma/\bar\nu) = (0.23\pm0.01,0.49\pm0.01)$. As $\alpha$ increases further, the estimates at $\alpha=4,5$ are $(\beta/\bar\nu, \gamma/\bar\nu) = (0.07\pm0.01,0.84\pm0.01)$ and $(\beta/\bar\nu, \gamma/\bar\nu) = (0.05\pm0.01,0.88\pm0.01)$, respectively. Both pairs of estimates are close to the 2D lattice result $(\beta/\bar\nu, \gamma/\bar\nu) = (0.05\pm0.01,0.86\pm0.01)$ in the last column (See Table~S1 in the Supplemental Material). The same conclusions hold for $C=2,3$, indicating that the critical behavior of SPP on Kleinberg networks under finite path budgets depends on $\alpha$. As $\alpha$ increases, the critical exponents cross over from those of ER random networks to those of 2D regular lattices, with the crossover occurring near $\alpha=3$. This behavior is consistent with the results for finite budgets shown in Figs.~\ref{Fig2} and \ref{Fig3}.

For the infinite path budget $C=N$, the critical exponent ratios $(\beta/\bar\nu,\gamma/\bar\nu)$ are $(0.21\pm0.01,0.56\pm0.01)$ and $(0.21\pm0.01,0.55\pm0.01)$ for $\alpha=0$ and $\alpha=1$, respectively, close to the values $(0.21\pm0.01,0.55\pm0.01)$ reported for ER random networks under an infinite budget~\cite{kim2024shortestpath}. Notably, these values are also similar to those obtained for Kleinberg networks at $\alpha=3$ under finite budgets $C=1,2,3$. For $\alpha=2$, the infinite-budget results are $(\beta/\bar\nu,\gamma/\bar\nu)=(0.03\pm0.01,0.98\pm0.01)$, indicating weak size dependence of the critical percolation strength and nearly linear growth of the critical  average cluster size with $N$. For $\alpha=3,4,5$, the exponent ratios are $(0.00\pm0.01,1.05\pm0.01)$, $(0.00\pm0.01,1.02\pm0.01)$, and $(0.00\pm0.01,1.02\pm0.01)$, respectively, close to the values $(0.00\pm0.01,1.02\pm0.01)$ obtained for 2D regular lattices under an infinite budget (See Table S1, Figs.~S2 and S3 in the Supplemental Material). These results indicate that, under an infinite path budget, the critical behavior of Kleinberg networks also depends on $\alpha$, with the critical exponent ratios crossing over from those of ER random networks to those of 2D regular lattices near $\alpha=2$. Specifically, when $\alpha \geq 2$, both ratios are close to the results of 2D regular lattices. However, under finite path budgets, these two ratios approach the results of 2D regular lattices only for $\alpha=4,5$.

\begin{figure*}[!tbp]
\centering
\includegraphics[width=0.85\linewidth]{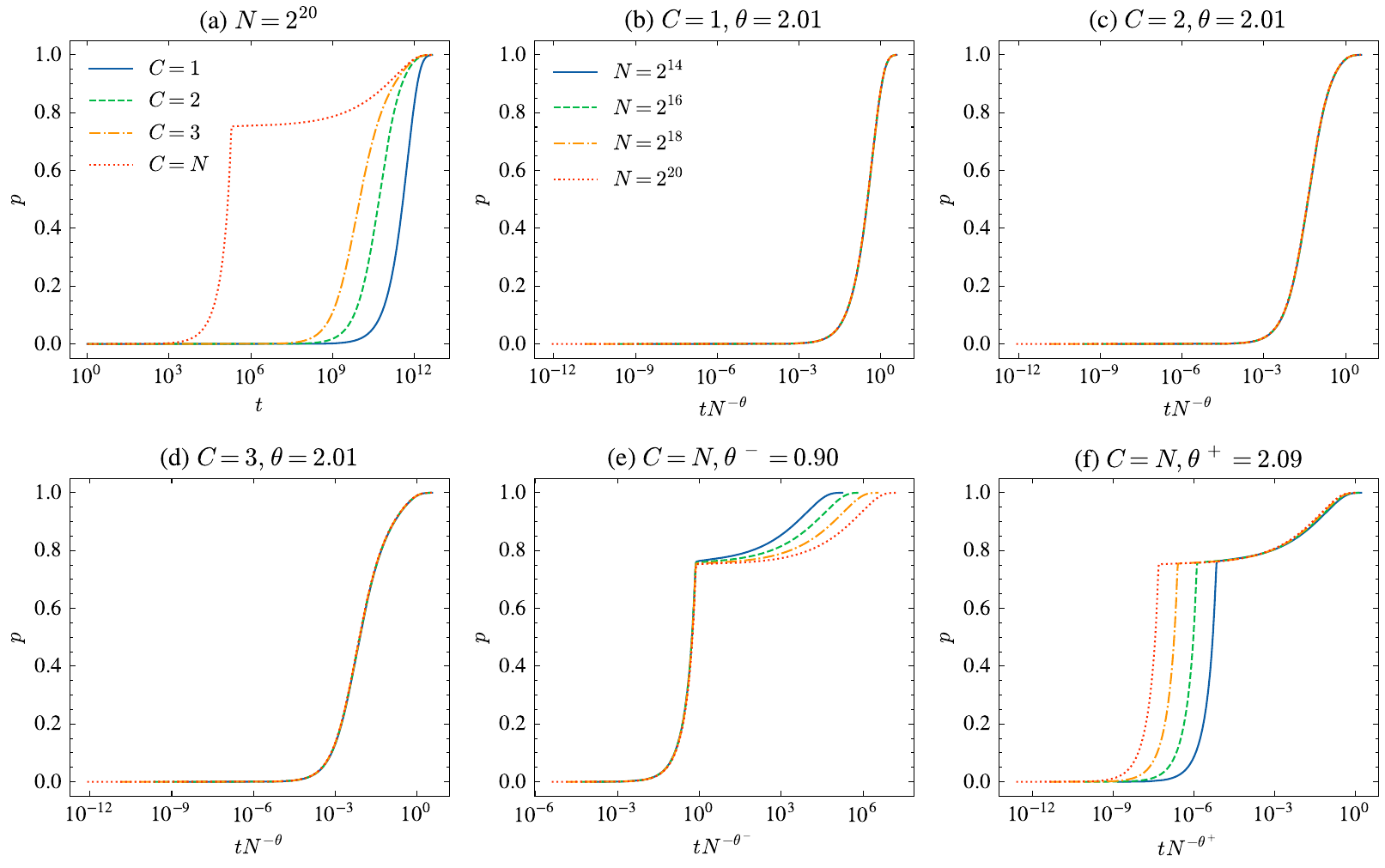}
\caption{Relationship between the two control parameters of SPP on Kleinberg networks with \(\alpha=0\). (a) Fraction of removed edges \(p\) as a function of the number of demanding agents \(t\) for different path budgets \(C\) at \(N=2^{20}\). (b) Data collapse for different network sizes at \(C=1\), obtained by rescaling \(t\) as \(tN^{-\theta}\) with \(\theta\approx 2\). (c) and (d) Same as (b) for \(C=2\) and \(C=3\), respectively. (e) Data collapse for the infinite path budget \(C=N\), obtained by rescaling \(t\) as \(tN^{-\theta^-}\). (f) Same as (e), with \(t\) rescaled as \(tN^{-\theta^+}\).}
\label{Fig6}
\end{figure*}

The preceding analysis characterizes network connectivity and its FSS at criticality in terms of the fraction of removed edges $p$, but does not quantify the number of demands required to reach a given state. To provide a physical interpretation of these results, we further examine the relationship between the two natural control parameters of the SPP model, $p$ and $t$. Here, $p$ is the fraction of edges removed from the initial network, and $t$ is the cumulative number of origin-destination demands, including those that do not trigger edge removal. We find that the number of demands $t$ required to reach a given $p$ decreases as $C$ increases. Under an infinite budget, a large fraction of edges is removed after relatively few demands, after which edge removal slows [Fig.~\ref{Fig6}(a)]. To examine the size dependence of this process, we perform an FSS analysis under finite path budgets using the following scaling form
\begin{equation}
 p \simeq F_C(tN^{-\theta}),
 \label{eq:result_demand_scaling}
\end{equation}
where $F_C(\cdot)$ is a universal scaling function, and $\theta$ characterizes how the number of demands required to reach comparable fractions of removed edges grows with $N$. For $\alpha=0$, setting $\theta=2.01$ yields an approximate collapse of the curves for different system sizes at each finite budget $C=1,2,3$ [Figs.~\ref{Fig6}(b)-(d)]. The results for different $\alpha$, summarized in Table~\ref{tab:theta_exponents}, show that $\theta\approx2$ for all finite budgets considered, indicating that the number of demands grows approximately quadratically with $N$. Indeed, $\theta=2.01$ for ER random networks~\cite{kim2024shortestpath} and $\theta=2.00$ for 2D regular lattices (See Fig.~S4(b) in the Supplemental Material). Thus, under finite path budgets, $\theta$ does not provide an effective indicator of the crossover from ER-like to 2D lattice-like behavior observed in Fig.~\ref{Fig5}.

\begin{table}[tp]
    \centering
\caption{Estimated scaling exponents \(\theta\), \(\theta^-\), and \(\theta^+\) for Kleinberg networks at different values of \(\alpha\) and \(C\).}
    \label{tab:theta_exponents}
\begin{ruledtabular}
\begin{tabular}{cccccc}
        $\alpha$
        & \multicolumn{3}{c}{$\theta$}
        & $\theta^{-}$ & $\theta^{+}$ \\
        \cline{2-4}
        & $C=1$ & $C=2$ & $C=3$
        & \multicolumn{2}{c}{$C=N$} \\
        \hline
0 & $2.01\pm0.01$ & $2.01\pm0.01$ & $2.01\pm0.01$ & $0.90\pm0.01$ & $2.09\pm0.01$ \\
1 & $2.01\pm0.01$ & $2.01\pm0.01$ & $2.01\pm0.01$ & $0.90\pm0.01$ & $2.09\pm0.01$ \\
2 & $2.01\pm0.01$ & $2.01\pm0.01$ & $2.01\pm0.01$ & $0.91\pm0.01$ & $2.09\pm0.01$ \\
3 & $2.00\pm0.01$ & $2.00\pm0.01$ & $2.00\pm0.01$ & $0.61\pm0.01$ & $2.09\pm0.01$ \\
4 & $2.00\pm0.01$ & $2.00\pm0.01$ & $2.00\pm0.01$ & $0.51\pm0.01$ & $2.09\pm0.01$ \\
5 & $2.00\pm0.01$ & $2.00\pm0.01$ & $2.00\pm0.01$ & $0.50\pm0.01$ & $2.09\pm0.01$ \\
\end{tabular}
\end{ruledtabular}
\end{table}

For infinite budget, two scaling regimes emerge, similar to those observed in ER random networks~\cite{kim2024shortestpath}. We take $t_c(N)$, defined by $p(t_c(N))=p_c(N)$, as the boundary between these regimes. For $t\leq t_c(N)$, rescaling the horizontal axis as $tN^{-\theta^-}$ yields an approximate collapse of the curves with $\theta^-=0.90\pm0.01$ [Fig.~\ref{Fig6}(e)]. For $t>t_c(N)$, an approximate collapse is obtained by rescaling the horizontal axis as $tN^{-\theta^+}$, with $\theta^+=2.09\pm0.01$ [Fig.~\ref{Fig6}(f)]. The last two columns of Table~\ref{tab:theta_exponents} list $\theta^-$ and $\theta^+$ for different $\alpha$. For $\alpha=0,1,2$, $\theta^-$ takes the values $0.90,0.90,0.91$, respectively, in close agreement with the results for ER random networks~\cite{kim2024shortestpath}. It decreases to $0.61$ at $\alpha=3$ and further to $0.51$ and $0.50$ at $\alpha=4$ and $5$, respectively, close to the results for 2D regular lattices (See Fig.~S4(d) in the Supplemental Material). In contrast, $\theta^+=2.09\pm0.01$ for all $\alpha$ considered. Thus, under an infinite path budget, $\theta^-$ provides an indicator of the crossover from ER-like to 2D regular-like behavior.

\begin{figure*}[!tbp]
\centering
\includegraphics[width=0.85\linewidth]{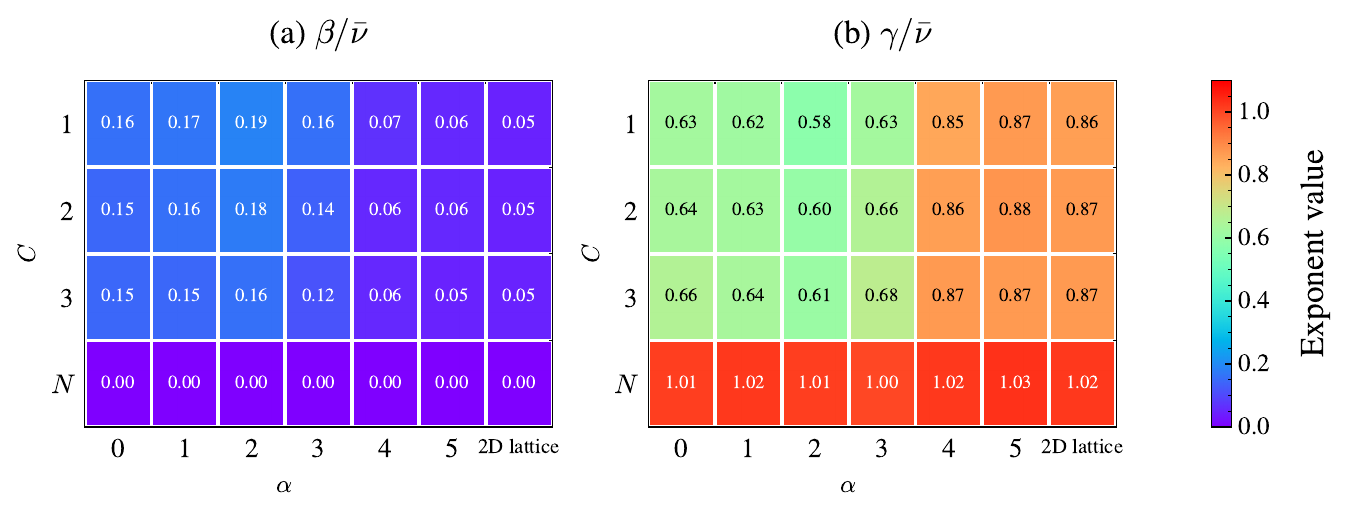}
\caption{Critical exponent ratios for Li networks at different values of \(\alpha\) and \(C\). Panels (a) and (b) show $\beta/\bar\nu$ and $\gamma/\bar\nu$, respectively. The last column shows the results for the 2D regular lattice at the same path budgets, as reported in Table~S1. All values are rounded to two decimal places, and standard deviations are omitted.}
\label{Fig7}
\end{figure*}

\subsection{Li networks}
For Li networks, we analyze the percolation strength $P$ and average cluster size $S$ using the same approach as for Kleinberg networks (see Figs.~S5-S7 in the Supplemental Material). We further extract the exponent ratios $\beta/\bar{\nu}$ and $\gamma/\bar{\nu}$ through FSS analyses of the percolation strength $P_c(N)$ and average cluster size $S_c(N)$ at criticality (see Fig.~S8 in the Supplemental Material). Figure~\ref{Fig7} presents the results for a total length budget $B=N$. For finite path budgets $C=1,2,3$, the exponent ratios vary with $\alpha$ in a manner similar to that observed for Kleinberg networks, with the most pronounced change occurring between $\alpha=3$ and $4$. For $\alpha=0,1,2,3$, the exponent ratios are similar across the three path budgets, with $\beta/\bar{\nu}$ consistently below the corresponding ER values and $\gamma/\bar{\nu}$ consistently above them. Taking $C=1$ as an example, $(\beta/\bar{\nu},\gamma/\bar{\nu})$ takes the values $(0.17\pm0.01,0.62\pm0.01)$, $(0.19\pm0.01,0.58\pm0.01)$, and $(0.16\pm0.01,0.63\pm0.01)$ for $\alpha=1,2,3$, respectively. As $\alpha$ increases from $3$ to $4$, $\beta/\bar{\nu}$ decreases from $0.16$ to $0.07$, while $\gamma/\bar{\nu}$ increases from $0.63$ to $0.85$. For $\alpha=4,5$, the exponent ratios are close to the values $(0.05\pm0.01,0.86\pm0.01)$ obtained for 2D regular lattices under the same path budget. Similar trends are also observed for $C=2,3$.

These results may be related to the constraint imposed by the total length budget on the number of added long-range links. For small $\alpha$, added links typically span large spatial distances, so even a few links can exhaust the budget. Within the range of system sizes considered, the number of these long-range links may be insufficient for the critical exponent ratios of Li networks to approach those of ER random networks. Indeed, the resulting Li networks retain an overall structure close to that of the underlying 2D regular lattice, making it difficult to fully resolve the effects of $\alpha$ on network structure and percolation behavior. As $\alpha$ increases, the typical length of added long-range links decreases, allowing more links to be added under the same total length budget. In this regime, the added links in both Li and Kleinberg networks predominantly connect nearby nodes, and the critical exponent ratios of both models approach those of 2D regular lattices.

To examine the influence of the total length budget $B$ on this critical behavior, we further consider $B=0.1N$ and $B=10N$. For small $\alpha$, reducing the budget to $B=0.1N$ further decreases the number of long-range links, yielding $\beta/\bar{\nu}\approx0.1$ and $\gamma/\bar{\nu}>0.7$. These ratios are closer to the values for 2D regular lattices than those obtained at $B=N$. Increasing the budget to $B=10N$ substantially increases the number of long-range links, yielding $\beta/\bar{\nu}\approx0.2$ and $\gamma/\bar{\nu}<0.6$, closer to the ER values than the results at $B=N$. For larger $\alpha$, the exponent ratios under both budgets remain close to the $B=N$ results shown in Fig.~\ref{Fig7}. Thus, within the ranges of system sizes and budgets considered, the sensitivity of the critical exponent ratios of Li networks to the total length budget is primarily confined to small $\alpha$.

Under an infinite path budget $C=N$, Li networks yield $\beta/\bar{\nu}\approx0$ and $\gamma/\bar{\nu}\approx1$ for all six values of $\alpha$, in agreement with the results for 2D regular lattices under the same path budget [Fig.~\ref{Fig7}]. In contrast, both critical exponent ratios of Kleinberg networks change markedly as $\alpha$ increases from $1$ to $2$ under an infinite path budget [Fig.~\ref{Fig5}]. These results indicate that, under finite path budgets, the critical exponent ratios for shortest-path percolation on both types of spatially embedded networks depend on $\alpha$. For Li networks, these ratios are also affected by the total length budget $B$ imposed on the long-range links added during network construction. Under an infinite path budget, the critical exponent ratios of Kleinberg networks retain their dependence on $\alpha$, whereas those of Li networks remain nearly constant over the range of $\alpha$ studied here.

\section{Discussion}\label{4}
In Sec.~\ref{3}, we compared SPP on 2D Kleinberg and Li networks at fixed absolute path budgets $C$, considering both finite budgets ($C=1,2,3$) and an infinite budget ($C=N$). However, we do not identify a crossover between these two behaviors within the budget range examined. Because the initial network's typical path length depends on network type, system size $N$, and distance-decay exponent $\alpha$, the same $C$ may impose substantially different relative constraints across networks. We therefore introduce a dimensionless relative budget coefficient $c>0$, using the initial average shortest-path length averaged over independent network realizations, $\ell_0$, as the reference scale, and set the absolute path budget to $C=\max\{1,\operatorname{round}(c\ell_0)\}$. By gradually increasing $c$ and using the results for $C=N$ as a benchmark, we examine how percolation on Kleinberg models evolves as the path constraint is relaxed and whether a crossover interval between finite- and infinite-budget behavior emerges.

\begin{figure*}[!tbp]
\centering
\includegraphics[width=0.85\linewidth]{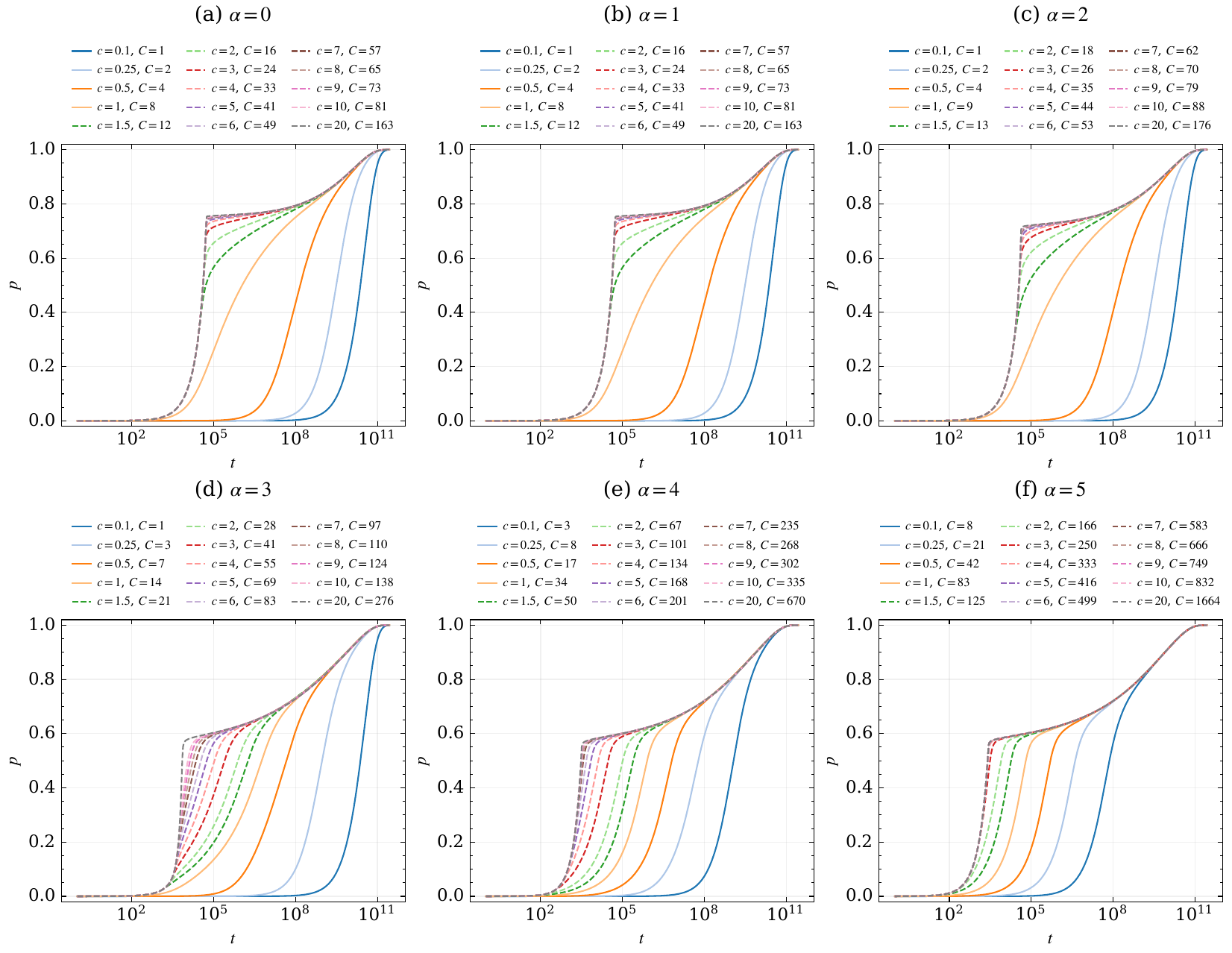}
\caption{Fraction of removed edges \(p\) as a function of the number of demanding agents \(t\) for Kleinberg networks of size \(N=2^{18}\) at different values of the relative path budget \(c\). The distance-decay exponent \(\alpha\), which governs the spatial distribution of long-range links, is set to (a) \(\alpha=0\), (b) \(\alpha=1\), (c) \(\alpha=2\), (d) \(\alpha=3\), (e) \(\alpha=4\), and (f) \(\alpha=5\), respectively. In all panels, the absolute path budget is \(C=\max\{1,\operatorname{round}(c\ell_0)\}\).}
\label{Fig8}
\end{figure*}

\begin{figure*}[tb]
\centering
\includegraphics[width=0.6\linewidth]{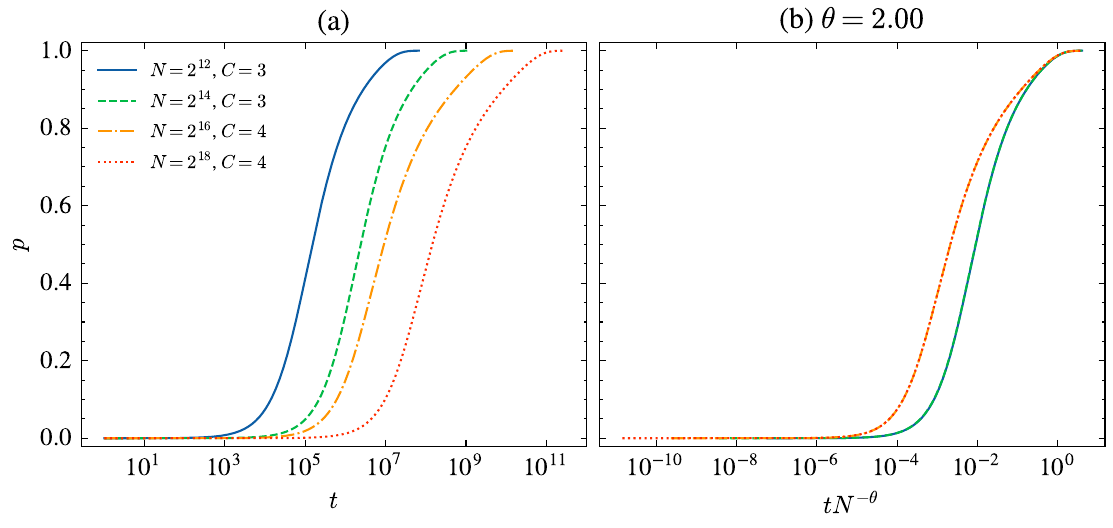}
\caption{Relationship between the two control parameters of SPP on Kleinberg networks of different sizes \(N\) with \(\alpha=0\). (a) Fraction of removed edges \(p\) as a function of the number of demanding agents \(t\) at a fixed relative path budget \(c=0.5\). (b) Data collapse of the curves in (a) obtained by rescaling the horizontal axis as \(tN^{-\theta}\), with \(\theta=2\).}
\label{Fig9}
\end{figure*}

\begin{figure*}[tb]
\centering
\includegraphics[angle=0,width=0.9\textwidth]{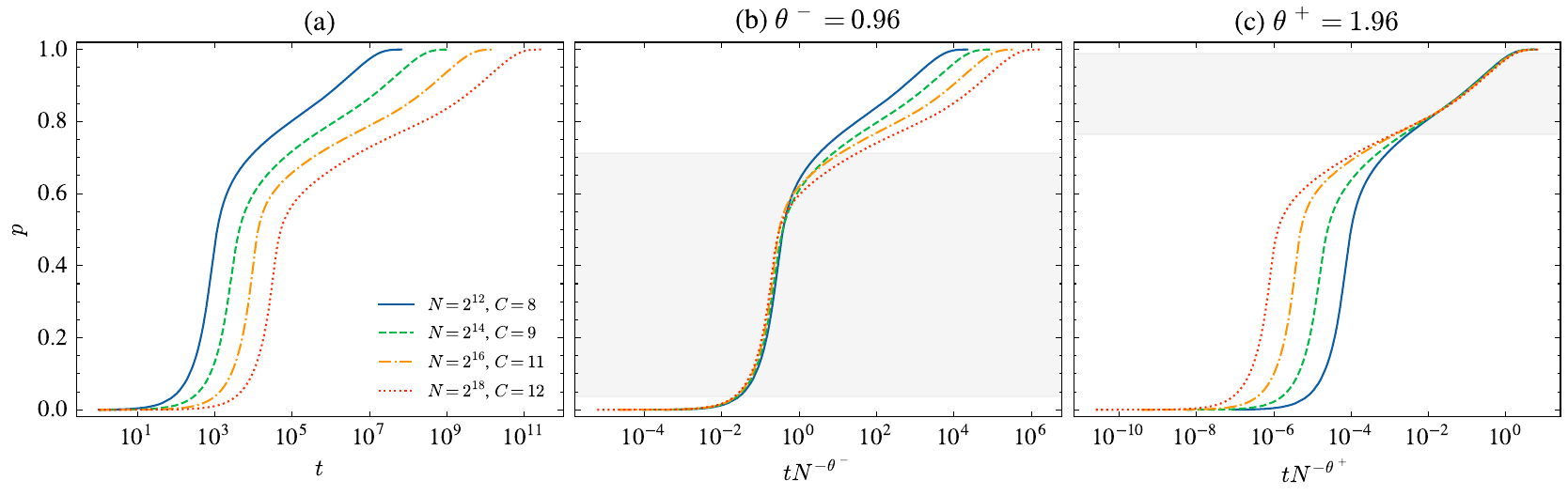}
\caption{Relationship between the two control parameters of SPP on Kleinberg networks of different sizes \(N\) with \(\alpha=0\). (a) Fraction of removed edges \(p\) as a function of the number of demanding agents \(t\) at a fixed relative path budget \(c=1.5\). (b) Data collapse of the curves in (a) obtained by rescaling \(t\) as \(tN^{-\theta^-}\), with \(\theta^-=0.96\). (c) Same as (b), with \(t\) rescaled as \(tN^{-\theta^+}\) and \(\theta^+=1.96\).}
\label{Fig10}
\end{figure*}

Figure~\ref{Fig8} shows the fraction of removed edges $p$ as a function of the cumulative number of demands $t$ for Kleinberg networks at different relative budget coefficients $c$. For $\alpha=0,1,2$, the dependence of $p$ on $t$ at $c<1$ (e.g., $c=0.5$) resembles that observed under finite absolute budgets in Fig.~\ref{Fig6}. For $c>1$ (e.g., $c=1.5$), it resembles SPP on ER random networks with $C=N^{1/3}$ and $C=\log N$~\cite{kim2024shortestpath}, exhibiting characteristics of infinite-budget behavior [Figs.~\ref{Fig8}(a)-(c)]. These results suggest that the crossover between finite- and infinite-budget behavior may occur near $c=1$ ($C=\ell_0$). For $\alpha=3,4,5$, the crossover may instead lie within $c<1$ ($C<\ell_0$) and shift toward smaller $c$ as $\alpha$ increases. One possible explanation is that the initial average shortest-path length $\ell_0$ grows with $\alpha$ in Kleinberg networks, which also increases the absolute path budget $C$ at a fixed $c$. For example, at $\alpha=4$, the curves already resemble those obtained under an infinite budget for $c\geq0.5$ [Fig.~\ref{Fig8}(e)], whereas at $\alpha=5$, this behavior is observed for $c\geq0.25$ [Fig.~\ref{Fig8}(f)].

To further examine these results, we perform FSS analyses analogous to those in Fig.~\ref{Fig6} for networks of different sizes at the same relative budget coefficient $c$. As noted above, a fixed $c$ may correspond to different absolute path budgets $C$ for different system sizes. For small $c$ (e.g., $c=0.5$), curves for networks of different sizes sharing the same $C$ collapse well according to Eq.~\eqref{eq:result_demand_scaling}, with $\theta \approx 2$. In contrast, curves corresponding to different absolute budgets do not readily collapse onto a single curve. For example, at $c=0.5$, networks of sizes $N=2^{12}$ and $N=2^{14}$ both have $C=3$, and rescaling the horizontal axis as $tN^{-\theta}$ yields good collapse with $\theta\approx2$. Similarly, networks of sizes $N=2^{16}$ and $N=2^{18}$ both have $C=4$, and the same rescaling yields good collapse, again with $\theta\approx2$. However, the collapsed curves for these two groups remain clearly separated, as shown in Fig.~\ref{Fig9}.

For larger relative budget coefficients (e.g., $c=1.5$), two distinct scaling regimes emerge [Fig.~\ref{Fig10}(a)]. Rescaling the horizontal axis as $tN^{-\theta^-}$ and $tN^{-\theta^+}$ before and after $t_c(N)$, respectively, yields curve collapse similar to that in Figs.~\ref{Fig6}(e) and \ref{Fig6}(f), as shown in Figs.~\ref{Fig10}(b) and \ref{Fig10}(c). As $c$ increases, the boundary between the two scaling regimes becomes clearer, and the curves progressively approach those obtained under the infinite path budget $C=N$ (see Figs.~S9-S16 in the Supplemental Material). Notably, within this range of $c$, good collapse is obtained in both regimes even when networks of different sizes at the same $c$ have different absolute path budgets $C$. This differs markedly from the scaling behavior for finite absolute budgets shown in Fig.~\ref{Fig9}.

We perform a similar analysis for ER random networks (see Fig.~S17 in the Supplemental Material) and obtain results consistent with those for Kleinberg networks at small $\alpha$: the crossover between finite- and infinite-budget behavior may occur near $c=1$ ($C=\ell_0$). As $\alpha$ increases, SPP on Kleinberg networks increasingly resembles that on 2D regular lattices (see Fig.~S18 in the Supplemental Material), and the crossover may lie within $c<1$ ($C<\ell_0$). Current understanding of this crossover is based primarily on numerical simulations, and a corresponding theoretical framework remains lacking. By examining SPP on spatially embedded networks with long-range connections, this study provides further insight into the crossover. Our results suggest that finite-budget behavior may cross over to infinite-budget behavior as the absolute path budget $C$ is increased to $c\ell_0$, with $c\leq1$. Since $\ell_0$ depends strongly on $\alpha$ at fixed $N$ for the spatial networks considered here, the crossover threshold may depend not only on network size but also on network topology.

However, the limited system sizes accessible to our simulations leave these results potentially subject to finite-size effects. The crossover point may drift as the system size increases further. It therefore remains to be established whether the relative budget coefficient at the crossover approaches a nonzero constant in the thermodynamic limit ($N \to \infty$) and whether its dependence on network topology persists in this limit. Nevertheless, our numerical results suggest that the initial average shortest-path length $\ell_0$ may serve as an important characteristic scale for describing the crossover between finite- and infinite-budget behavior. This observation offers a possible starting point for understanding the scaling behavior of SPP under different budget constraints and developing a corresponding theoretical framework.

\section{Conclusions}\label{5}
We have investigated SPP transitions on 2D Kleinberg and Li networks. Under finite path budgets $C=1,2,3$, the critical exponent ratios of both spatial network models depend on $\alpha$. For small $\alpha$, the ratios for Kleinberg networks are close to the ER values under finite budgets, whereas those for Li networks deviate from this benchmark. For larger $\alpha$, the ratios for both models approach the estimates for 2D regular lattices under finite budgets. Under an infinite path budget $C=N$, the two models exhibit different dependences on $\alpha$. For Kleinberg networks, the critical exponent ratios at $\alpha=0,1$ are close to the ER values under an infinite budget~\cite{kim2024shortestpath} and approach the corresponding lattice values as $\alpha$ increases. For Li networks, the ratios remain close to the infinite-budget lattice values throughout the range $\alpha=0,1,\ldots,5$ considered. At criticality, this corresponds to a weak dependence of the percolation strength on network size and approximately linear growth of the average cluster size with $N$.

In the Kleinberg model, the optimal exponent for greedy navigation based on local information, $\alpha_{\mathrm{opt}}=d$, provides a benchmark for examining the parameter dependence of SPP~\cite{kleinberg2000navigation}. For 2D Kleinberg networks, the most pronounced changes in the critical exponent ratios occur between the adjacent sampled values $\alpha=1$ and $2$ under an infinite path budget, whereas under finite path budgets they occur in the range $\alpha>2$. Under an infinite budget, the exponent $\theta^-$ governing the scaling of the number of demands before criticality changes primarily between $\alpha=2$ and $3$. These results indicate that SPP behavior near $\alpha=2$ depends on network construction and the path budget, and that critical scaling and the dynamics of path consumption can change over different parameter ranges.

Finally, we find that the initial average shortest-path length $\ell_0$ provides a reference scale for estimating the budget crossover. With the relative path budget defined as $c=C/\ell_0$, the crossover between finite- and infinite-budget behavior may occur near $C=\ell_0$ for small $\alpha$ and within $C<\ell_0$ for larger $\alpha$, over the range of 2D Kleinberg network sizes considered. Current numerical evidence indicates that SPP behavior near $\alpha=2$ depends on the path budget and the constraints on long-range link construction. Whether the condition for optimal local navigation can serve as a unified criterion for SPP criticality therefore remains to be established. Moreover, within the range of system sizes examined, the location of the budget crossover and its relation to $\ell_0$ may be affected by finite-size effects. Developing an analytical framework to explain the mechanism underlying this crossover and characterize its behavior in the thermodynamic limit remains a challenge for future work.

\section*{ACKNOWLEDGEMENT}
This work was supported in part by the National Natural Science Foundation of China under Grant Nos. 62506271 and 62606378, and in part by the Natural Science Foundation of Hubei Province of China under Grant No. 2025AFB234.

\section*{DATA AVAILABILITY}
The source code for obtaining the simulation results of this article is publicly available~\cite{Source_code}.

%\clearpage
\renewcommand{\refname}{References}

\end{document}